\documentclass[aps,twocolumn,superscriptaddress,prc]{revtex4}
\usepackage{amsmath}
\usepackage{epsfig}
\usepackage{subcaption}
\usepackage{multirow} 
\usepackage{slashed}
\usepackage{amsmath}
\usepackage{caption}
\usepackage{color}
\usepackage{float}
\usepackage{graphicx}
\usepackage[colorlinks,
            linkcolor=blue,
            anchorcolor=blue,
            citecolor=blue
            ]{hyperref}
\usepackage[justification=raggedright,singlelinecheck=false]{caption}

\def\bea#1\eea{\begin{align}#1\end{align}}

\newcommand{\bef}{\begin{figure}[!htp]}
\newcommand{\eef}{\end{figure}}

\begin{document}
\title{Medium modification of the angle between heavy-flavor jet axes in high-energy nuclear collisions}

\author{Shi-Lei Tao}
\affiliation{Key Laboratory of Quark $\&$ Lepton Physics (MOE) and Institute of Particle Physics, Central China Normal University, Wuhan 430079, China}

\author{Yao Li}
\affiliation{College of Computer Technology, Wuhan Institute of Shipbuilding Technology, Wuhan 430050, China}

\author{Sa Wang}
\affiliation{College of Science, China Three Gorges University, Yichang 443002, China}

\author{Ben-Wei Zhang}
\email{bwzhang@ccnu.edu.cn}
\affiliation{Key Laboratory of Quark $\&$ Lepton Physics (MOE) and Institute of Particle Physics, Central China Normal University, Wuhan 430079, China}


\begin{abstract}
We present a theoretical study of the medium-induced modifications of the angle between heavy-flavor jet axes ($\Delta R_{\rm axis}$) in PbPb collisions at $\sqrt{s_\text{NN}}=5.02~\text{TeV}$. 
The initial production of heavy-flavor jets is simulated with \textsc{Powheg}+\textsc{Pythia}8, and their evolution in the quark-gluon plasma (QGP) is described by the SHELL transport model. 
We find that jet quenching leads to distinct modifications across the two jet-$p_{\rm T}$ intervals.
For $10 < p_{\rm T,jet} < 20$~GeV/$c$, both $\Delta R_{\rm WTA-STD}$ and $\Delta R_{\rm WTA-SD}$ exhibit medium-induced broadening, with a weaker modification for the latter. 
For $20 < p_{\rm T,jet} < 50$~GeV/$c$, the $\Delta R_{\rm WTA-STD}$ modification reflects a competition between medium-induced broadening and preferential quenching of wider jets, whereas $\Delta R_{\rm WTA-SD}$ shows a clearer narrowing-like modification due to the reduced sensitivity to soft wide-angle radiation after grooming.
We further investigate the jet-radius dependence of the $\Delta R_{\rm WTA\!-\!STD}$ distributions and find that the magnitude of the nuclear modification varies significantly with $R$. 
Turning to the flavor dependence, we observe that for $10 < p_{\rm T,jet} < 20$~GeV/$c$ the $\Delta R_{\rm WTA-STD}$ distributions become progressively narrower from inclusive jets to ${\rm D}^0$-tagged jets and then to ${\rm B}^0$-tagged jets in both pp and PbPb collisions.
Whereas the $\Delta R_{\rm WTA-STD}$ distribution of inclusive jets exhibits a slight narrowing in PbPb compared to pp, that of heavy-flavor jets shows a clearer broadening due to weaker selection bias. Notably, we demonstrate an enhancement of up to a factor of 1.9 at large $\Delta R_{\rm WTA-STD}$ for ${\rm B^0}$-tagged jets.
\end{abstract}

\maketitle

\section{Introduction}
\label{sec:I}
The quark-gluon plasma (QGP), a deconfined state of strongly interacting matter anticipated in early theoretical studies~\cite{Freedman:1976ub,Shuryak:1977ut}, has been extensively investigated through high-energy heavy-ion collisions at the Relativistic Heavy Ion Collider (RHIC) and the Large Hadron Collider (LHC)~\cite{Busza:2018rrf}.
Heavy quarks, namely charm and bottom quarks, are produced predominantly in initial hard scatterings owing to their large masses, while their thermal production is generally expected to be subleading at current collider energies~\cite{Song:2024hvv,Zhang:2007yoa}.  
Hence, they experience the full evolution of the medium, and the resulting heavy-flavor observables encode information about heavy-quark energy loss and transport in the QGP.
Comprehensive experimental measurements and theoretical investigations of heavy-flavor hadron observables, such as the nuclear modification factor $R_{\mathrm{AA}}$~\cite{STAR:2014wif,CMS:2017qjw,CMS:2017uoy,Ke:2018tsh,He:2014cla,Cao:2015hia}, collective flow $v_\mathrm{n}$~\cite{STAR:2017kkh,ALICE:2017pbx,STAR:2019clv,CMS:2017vhp,CMS:2021qqk,Xu:2025ivv,vanHees:2007me,vanHees:2005wb,Alberico:2013bza,Cao:2016gvr,Das:2016cwd,Xu:2015bbz,Cao:2011et,Moore:2004tg,Cao:2013ita}, and the baryon-to-meson ratio $\Lambda_c^+/\mathrm{D^0}$~\cite{STAR:2019ank,ALICE:2021bib,Cao:2019iqs,He:2019vgs}, have substantially improved our understanding of energy-loss mechanisms and transport properties of heavy quarks~\cite{Dong:2019byy,Cao:2018ews}.
Jet substructure observables provide powerful probes of jet formation and evolution in the QGP by exploiting the energy and particle distributions within a jet.
With increasing experimental statistics and improved detector performance, numerous jet substructure observables have been proposed and extensively measured, including the groomed jet radius $\theta_\mathrm{g}$ and momentum splitting  fraction $z_\mathrm{g}$~\cite{ALICE:2022phr,Wang:2022yrp}, the longitudinal momentum fraction $z_{||}$~\cite{ALICE:2022mur,Li:2022tcr}, the jet angularity $\lambda^{\kappa}_\alpha$~\cite{ALargeIonColliderExperiment:2026ddj,Li:2024pfi}, and the energy-energy correlator $\Sigma_{\rm EEC}(R_L)$~\cite{ALICE:2025igw,Xing:2024yrb}.

Beyond the observables discussed above, the angle between different jet axes, $\Delta R_{\mathrm{axis}}$, provides a sensitive probe of jet formation and modification in the medium.
It is defined as
\begin{equation}
\Delta R_\mathrm{axis} =  \sqrt{(\eta_\mathrm{axis,1} - \eta_\mathrm{axis,2})^2 + (\phi_\mathrm{axis,1} - \phi_\mathrm{axis,2})^2},
\label{eq:1}
\end{equation}
where $\eta_{\mathrm{axis,\, i}}$ and $\phi_{\mathrm{axis,\, i}}$ denote the pseudorapidity and azimuthal angle of the $i$-th axis, respectively.
In this study, we consider four jet axis definitions:
\begin{itemize}
\item[--] $\mathbf{D^0}$: defined by the direction of the $\mathrm{D^0}$ meson within the $\mathrm{D^0}$-tagged jet~\cite{ALICE:2025ygv}.

\item[--] \textbf{Standard (STD)}: defined by clustering jets with the anti-$k_\mathrm{T}$ algorithm~\cite{Cacciari:2008gp} using the $E$-scheme recombination. The STD axis is determined by all jet constituents, including soft and hard particles.
	
\item[--] \textbf{Soft Drop (SD)}: defined by reclustering the jet constituents with the Cambridge--Aachen (C/A) algorithm~\cite{Dokshitzer:1997in} and then removing the softer branch at each splitting that fails the Soft Drop condition: $\frac{\min(p_{\mathrm{T},1},p_{\mathrm{T},2})}{p_{\mathrm{T},1}+p_{\mathrm{T},2}}>z_{\mathrm{cut}}\left(\frac{\Delta R_{12}}{R}\right)^{\beta}$~\cite{Larkoski:2014wba}.
	
\item[--] \textbf{Winner-Take-All (WTA)}: defined by reclustering the jet constituents using the C/A algorithm and the WTA recombination scheme~\cite{Bertolini:2013iqa}, where the merged branch is assigned the summed $p_\mathrm{T}$ and the direction of the harder branch.
\end{itemize}
The concept of the angle between jet axes was first studied systematically by Cal \emph{et al.}~\cite{Cal:2019gxa}.
Subsequently, the ALICE Collaboration measured this observable for inclusive jets in both pp and PbPb collisions at $\sqrt{s_{\mathrm{NN}}} = 5.02~\mathrm{TeV}$~\cite{ALICE:2022rdg,ALICE:2023dwg}.
Experimental data indicate that the \(\Delta R_{\mathrm{WTA\!-\!STD}}\) distribution in PbPb collisions is narrower than that in pp collisions, which appears to contradict the naive expectation of in-medium intra-jet broadening.
A possible explanation for this narrowing is selection bias, whereby selected jets are more likely to have suffered relatively small energy loss in the QGP.
Based on these measurements, Kang \emph{et al.}~\cite{Kang:2023ycg} employed a matching-jet method to track the in-medium jet evolution and found a pronounced broadening of the $\Delta R_{\mathrm{WTA\!-\!STD}}$ distribution in PbPb collisions.
By tracking the same jet before and after traversing the medium, one can effectively remove the selection bias.
The CMS Collaboration further used photon-tagged jet events to reduce selection bias and still observed signs of narrowing at small $\Delta R_{\mathrm{WTA\!-\!STD}}$ for higher $p_{\mathrm{T}}$ jets in the most central PbPb collisions, consistent with the behavior seen in inclusive jets~\cite{CMS:2026szl}.

Extending the study from inclusive jets to heavy-flavor jets provides additional physics sensitivity.
Here, heavy-flavor jets are defined by the presence of at least one heavy-flavor hadron among their constituents.
The heavy-quark mass suppresses gluon radiation at angles $\theta \lesssim m_\mathrm{Q}/E_\mathrm{Q}$, known as the dead-cone effect~\cite{Dokshitzer:1991fd,ALICE:2021aqk}, thereby modifying the angular structure of the parton shower.
Heavy-flavor jets are not affected by variations in the quark/gluon fraction and experience relatively less energy loss~\cite{Zhang:2003wk,Armesto:2003jh,Cunqueiro:2022svx,Liu:2022kzv,Dokshitzer:2001zm}, which mitigates selection bias.
These features can lead to qualitatively different $\Delta R_{\mathrm{axis}}$ distributions compared with inclusive jets.
Therefore, measurements of $\Delta {R_\mathrm{axis}}$ for heavy-flavor jets can help constrain mass effects and the flavor dependence of medium-induced modifications.
Recently, the ALICE Collaboration reported the first measurement of  $\mathrm{D^0}$-tagged jet axes differences in pp collisions at $\sqrt{s} = 5.02~\mathrm{TeV}$~\cite{ALICE:2025ygv}, providing an essential baseline for future studies of $\Delta {R_\mathrm{axis}}$ in heavy-ion collisions.
In this context, $\Delta R_{\mathrm{D^0\!-\!STD}}$ is equivalent to the radial distance $r$ of the $\mathrm{D^0}$ meson in previous studies~\cite{CMS:2019jis,Wang:2019xey,Wang:2020ukj}.

In this paper, we present a theoretical study of the angle between heavy-flavor jet axes $\Delta R_{\mathrm{axis}}$ in high-energy nuclear collisions.
The initial production of heavy-flavor jets is computed with \textsc{Powheg}+\textsc{Pythia}8~\cite{Nason:2004rx,Frixione:2007vw,Alioli:2010xd}, while the in-medium evolution is implemented using a Langevin transport approach that takes into account both collisional (elastic) and radiative (inelastic) interactions.
By studying the modification of heavy-flavor jet $\Delta R_{\mathrm{axis}}$ distributions in nucleus--nucleus collisions, we probe the intra-jet broadening and the dead-cone effect.
We calculate several $\Delta R_{\mathrm{axis}}$ distributions in pp collisions at $\sqrt{s} = 5.02~\mathrm{TeV}$ and compare them with the recently reported ALICE measurements.
We predict that the $\Delta R_{\mathrm{axis}}$ distributions in central 0-10\% PbPb collisions at $\sqrt{s_{\mathrm{NN}}} = 5.02~\mathrm{TeV}$ become broader relative to those in pp collisions.

The paper is organized as follows: Sec.~\ref{sec:II} describes the simulation framework and presents the vacuum $\Delta R_{\mathrm{axis}}$ distributions of
$\mathrm{D^0}$-tagged jets in pp collisions. Sec.~\ref{sec:III} outlines the in-medium transport model for heavy-flavor jets in nucleus--nucleus collisions.
Sec.~\ref{sec:IV} focuses on the medium modification of $\Delta R_{\mathrm{axis}}$ distributions. Finally, conclusions are presented in Sec.~\ref{sec:V}.

\section{VACUUM BASELINE}
\label{sec:II}

\begin{figure*}[!t]	\includegraphics[width=0.96\textwidth]{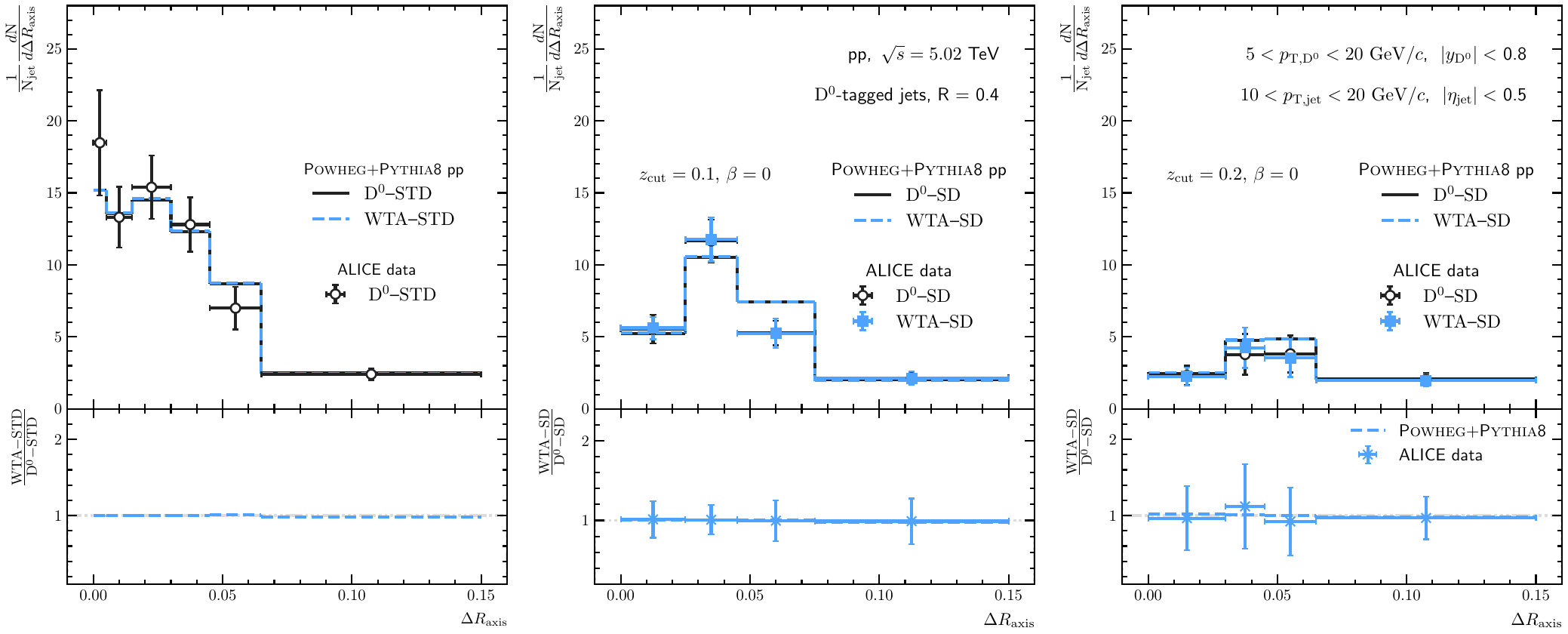}
\caption{Predictions from \textsc{Powheg}+\textsc{Pythia}8 compared with ALICE data~\cite{ALICE:2025ygv} for $\Delta R_{\mathrm{D^0\!-\!STD}}$ and $\Delta R_{\mathrm{WTA\!-\!STD}}$ distributions (left), and $\Delta R_{\mathrm{D^0\!-\!SD}}$ and
$\Delta R_{\mathrm{WTA\!-\!SD}}$ distributions with $z_\mathrm{cut}=0.1$, $\beta=0$ (middle) and $z_\mathrm{cut}=0.2$, $\beta=0$ (right). Jets are reconstructed with $R=0.4$ for $10 < p_{\mathrm{T,\,jet}} < 20$~GeV/$c$ at $\sqrt{s}=5.02$~TeV. All distributions are normalized to the total number of $\mathrm{D^0}$-tagged jets before Soft Drop grooming in pp collisions, following the experimental definition.}
\label{vacuum-base}
\end{figure*}

In this work, we simulate jet production using the \textsc{Powheg}+\textsc{Pythia}8 approach, where the former provides the next-to-leading-order (NLO) matrix elements~\cite{Nason:2004rx,Frixione:2007vw,Alioli:2010xd} and the latter performs the parton shower (PS) simulation~\cite{Bierlich:2022pfr}.
The CT14nlo parton distribution functions (PDFs)~\cite{Dulat:2015mca} are used as input to simulate the QCD dijet processes~\cite{Alioli:2010xa}.
Hadronization in vacuum is performed using the Colorless Hadronization prescription developed by the JETSCAPE Collaboration~\cite{Putschke:2019yrg} based on the Lund string fragmentation model.
Jets are reconstructed using the FastJet package~\cite{Cacciari:2011ma} with the anti-$k_{\mathrm{T}}$ algorithm~\cite{Cacciari:2008gp}, a resolution parameter of $R = 0.4$ and the $E$-scheme recombination.
We refer to jets that contain at least one $\mathrm{D^0}$ meson or its antiparticle as $\mathrm{D^0}$-tagged jets.
Following the ALICE setup~\cite{ALICE:2025ygv}, jets are reconstructed from charged hadrons with $p_{\mathrm{T}} > 0.15~\mathrm{GeV}/c$ and $|\eta| < 0.9$, and the jet axes are required to lie within $|\eta_{\mathrm{jet}}| < 0.9 - R$ to ensure full jet containment.

We compare our results with the ALICE data in Fig.~\ref{vacuum-base}.
The selection criteria are $10 < p_{\mathrm{T,\,jet}} < 20~\mathrm{GeV}/c$ and $|\eta_{\mathrm{jet}}| < 0.5$ for jets, and $5 < p_{\mathrm{T,\,D^0}} < 20~\mathrm{GeV}/c$ and $|y_{\mathrm{D^0}}| < 0.8$ for $\mathrm{D^0}$ mesons.
Our calculations provide a reasonable description of the ALICE $\Delta R_{\mathrm{axis}}$ measurement.
The normalized $\Delta R_{\mathrm{D^0\!-\!STD}}$ and $\Delta R_{\mathrm{WTA\!-\!STD}}$ distributions are nearly identical, and their ratio remains close to unity.
The same near coincidence is observed between the $\Delta R_{\mathrm{D^0\!-\!SD}}$ and $\Delta R_{\mathrm{WTA\!-\!SD}}$ distributions for both $z_\mathrm{cut}$ values.
These results indicate that the WTA axis is nearly aligned with the $\mathrm{D^0}$ axis.
This observation is consistent with the discussion in Sec.~\ref{sec:I}, where the WTA axis is expected to align with the most energetic particle.
The ALICE data show that about 99\% of the $\Delta R_{\mathrm{WTA\!-\!D^0}}$ values are smaller than 0.005, indicating that the $\mathrm{D^0}$ meson is typically the leading constituent in $\mathrm{D^0}$-tagged jets.
For notational simplicity, we take the $\mathrm{D^0}$-based notation in the following discussion of $\mathrm{D^0}$-tagged jets, given the near coincidence of $\mathrm{WTA}$ and $\mathrm{D^0}$ axes.
A sharp spike is observed near $\Delta R_{\mathrm{axis}} \approx 0$ in the $\Delta R_{\mathrm{D^0\!-\!STD}}$ distributions, corresponding to jets in which the STD axis is closely aligned with the $\mathrm{D^0}$ axis.
These jets either have large momentum asymmetry or consist of the $\mathrm{D^0}$ alone.
Consequently, there is not sufficient constituent momentum to deflect the STD axis away from the $\mathrm{D^0}$ axis, as confirmed by the $\Delta R_{\mathrm{D^0\!-\!SD}}$ distribution.
This behavior is a direct consequence of the dead-cone effect, where gluon radiation from heavy quarks is suppressed at angles smaller than $m_\mathrm{Q}/E_\mathrm{Q}$.
When Soft Drop grooming~\cite{Larkoski:2014wba} is applied, jets with highly asymmetric branchings are removed, leading to a visible depletion around $\Delta R_{\mathrm{axis}} \approx 0$ in the $\Delta R_{\mathrm{D^0\!-\!SD}}$ distributions.
This depletion becomes increasingly pronounced as the grooming parameter is raised from $z_\mathrm{cut} = 0.1$ to $z_\mathrm{cut} = 0.2$, as illustrated by comparing the middle and right panels of Fig.~\ref{vacuum-base}.
A larger $z_{\mathrm{cut}}$ eliminates a greater fraction of these asymmetric jets, leaving predominantly jets with a hard splitting in this region.
The larger $\Delta R_{\mathrm{axis}}$ region is dominated by more symmetric jets, which are less sensitive to the Soft Drop condition and thus more likely to survive grooming.

\section{SHELL TRANSPORT MODEL}
\label{sec:III}

\begin{figure*}[!t]
\includegraphics[width=0.90\textwidth]{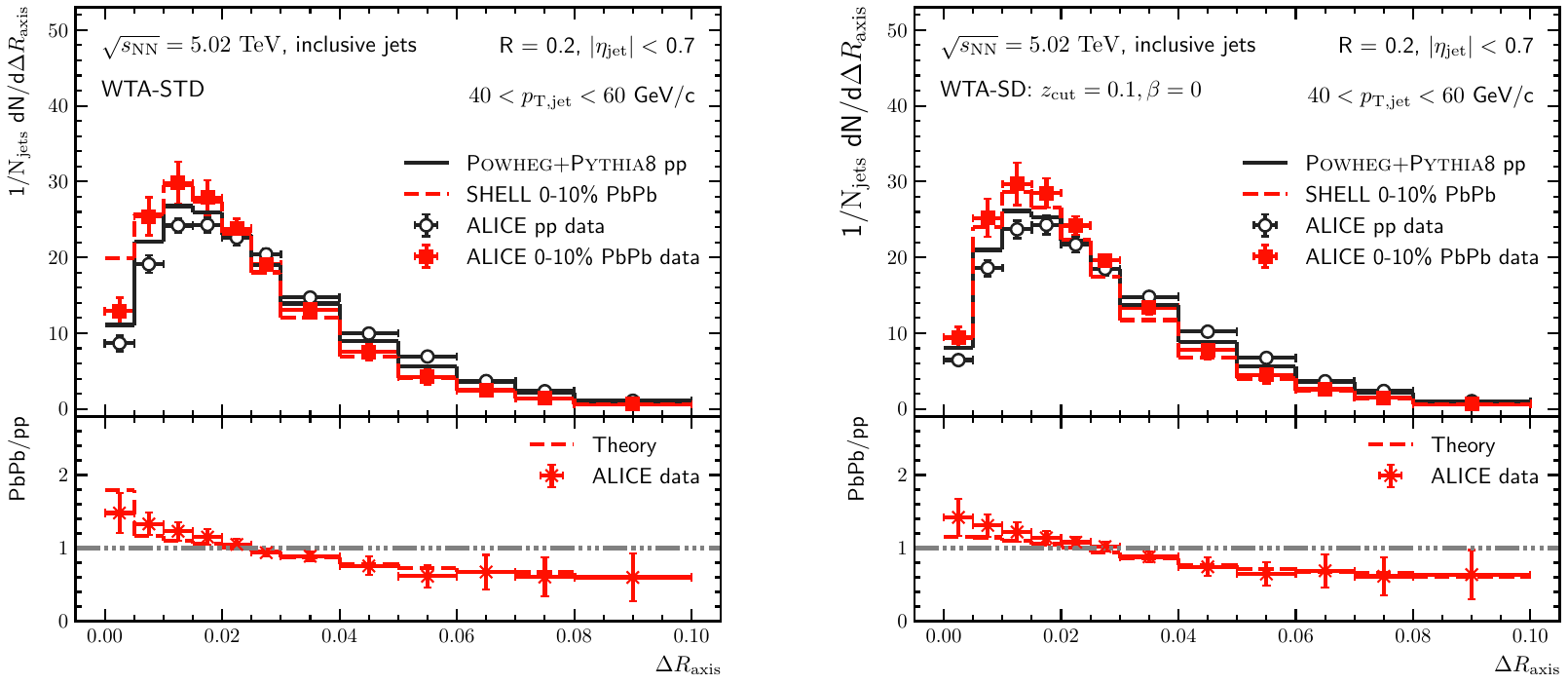}
\caption{Normalized $\Delta R_{\mathrm{WTA\!-\!STD}}$ and $\Delta R_{\mathrm{WTA\!-\!SD}}$ distributions for inclusive jets in pp and 0-10\% PbPb collisions at $\sqrt{s_{\mathrm{NN}}}=5.02$~TeV, including our theoretical results and ALICE data~\cite{ALICE:2022rdg,ALICE:2023dwg}.
The PbPb/pp ratios are shown in the lower panels. All distributions are normalized to the total number of inclusive jets before Soft Drop grooming in the corresponding collision system.}
\label{incl-medium}
\end{figure*}

We simulate the in-medium evolution of heavy-flavor jets using the SHELL (Simulating Heavy Quark Energy Loss with Langevin equations) model~\cite{Dai:2018mhw, Wang:2019xey, Wang:2020ukj, Li:2024uzk, Wang:2025mkw, Wang:2024plm, Wang:2020qwe}.
In the limit of small momentum transfer, the multiple elastic scatterings between heavy quarks and thermal partons can be regarded as Brownian motion and thus are typically described by the Langevin equation:
\begin{align}
\vec{x}(t+\Delta t) & = \vec{x}(t) + \frac{\vec{p}(t)}{E} \Delta t,  \label{eq:2}\\
\vec{p}(t+\Delta t) & = \vec{p}(t) - \eta_D \vec{p}(t) \Delta t + \vec{\xi}(t) \Delta t - \vec{p}_{\mathrm{g}}, \label{eq:3}
\end{align}
where $\Delta t$ is the time step in the Monte Carlo simulation.
The drag coefficient $\eta_D$ controls the energy-dissipation rate of heavy quarks in the medium, while the stochastic term $\vec{\xi}(t)$ represents the random kicks from thermal partons.
The stochastic term $\vec{\xi}(t)$ is assumed to follow a Gaussian distribution with zero mean and a variance $\kappa/\Delta t$, where $\kappa$ denotes the momentum diffusion coefficient.
These two terms capture the elastic interactions between heavy quarks and thermal partons in the QGP.
The momentum diffusion coefficient $\kappa$ is related to the drag coefficient $\eta_D$ via the fluctuation-dissipation relation: $\kappa = 2\eta_D E T = 2T^2/D_s$.
We set $2\pi T D_\mathrm{s} = 4.0$, where the spatial diffusion coefficient $D_s$ is constrained by the $\chi^2$ fit to the D-meson $R_{\mathrm{AA}}$ data~\cite{CMS:2017qjw,ALICE:2018lyv}.
The fitted $D_s$ effectively encodes non-perturbative effects in heavy-quark diffusion. 
This is particularly important for low-$p_{\mathrm{T}}$ heavy quark dynamics in heavy-ion collisions.
The momentum recoil term $ -\vec{p}_{\mathrm{g}}$ characterizes the momentum modification arising from medium-induced gluon radiation.
In this work, we utilize the radiative gluon spectrum from the higher-twist formula~\cite{Guo:2000nz,Zhang:2004qm,Zhang:2003yn,Zhang:2003wk,Majumder:2009ge}:
\begin{equation}
\frac{dN}{dx dk_\perp^2 dt} = \dfrac{2 \alpha_s C_s P(x) \hat{q}}{\pi k_\perp^4} \sin^2( \frac{t - t_i}{2 \tau_f} ) ( \frac{k_\perp^2}{k_\perp^2 + x^2 M^2} )^4,
\label{eq:4}
\end{equation}
where $x$ and $k_\perp$ are the energy fraction and transverse momentum of radiated gluons, respectively.
Here, $\alpha_s$ is the strong coupling constant, $C_s$ is the quadratic Casimir factor, and $P(x)$ is the vacuum splitting function~\cite{Deng:2009ncl}.
The jet transport coefficient $\hat{q} \propto q_0 (T/T_0)^3$ characterizes transverse-momentum broadening and the strength of bremsstrahlung radiation.
We take $q_0 = 1.2~\text{GeV}^2/\text{fm}$, which is extracted from identified hadron production~\cite{Ma:2018swx}.
The parameter $t_i$ indicates the onset time of the radiation process, and $\tau_f = 2Ex(1-x)/(k_\perp^2 + x^2 M^2)$ is the radiated gluon formation time.
Here, $M$ is the mass of the parent parton. The factor $(k_\perp^2/(k_\perp^2 + x^2 M^2))^4$ suppresses small-angle ($\theta < M/E$) gluon radiation, reflecting the dead-cone effect of heavy quarks in the medium.
The number of radiated gluons $n$ is sampled from the Poisson distribution $P(n) = \lambda^n e^{-\lambda}/n!$, where $\lambda$ is the average number of radiated gluons $\langle N(t, \Delta t) \rangle$ in each time interval $\Delta t$.
A lower energy cutoff on the radiated gluons is imposed to ensure that the heavy quark can reach thermal equilibrium.
We set the minimum energy to be $E_0 = \mu_D = \sqrt{4\pi \alpha_s}T$, where $\mu_D$ is the Debye screening mass.
For jet substructure observables, it is essential to account for the elastic energy loss of light partons (gluons and light quarks).
The elastic contribution is effectively described by the hard thermal loop (HTL) approximation: $\frac{dE_{\mathrm{coll}}}{dz}= \frac{\alpha_s C_s \mu_D^2}{2} \ln \frac{\sqrt{E T}}{\mu_D}$~\cite{Neufeld:2010xi}.

The collisional energy lost by energetic partons is deposited into the medium, generating a wake that produces additional soft hadrons.
We adopt a medium-response prescription based on the Cooper--Frye formula~\cite{Cooper:1974mv,Casalderrey-Solana:2014bpa,Casalderrey-Solana:2016jvj} at the freeze-out hypersurface:
\begin{align}
E \frac{d\Delta N}{d^3p} =
\  & \frac{1}{32\pi} \frac{m_{\mathrm{T}}}{T^5} \cosh(y - y_j) \exp\left[ -\frac{m_{\mathrm{T}}}{T} \cosh(y - y_j) \right]  \notag  \\
& \times \{ p_{\mathrm{T}} \Delta P_{\mathrm{T}} \cos(\phi - \phi_j) \notag \\
& + \frac{1}{3} m_{\mathrm{T}} \Delta M_{\mathrm{T}} \cosh(y - y_j) \},
\label{eq:5}
\end{align}
where $y_j$ and $\phi_j$ are the rapidity and azimuthal angle of the energetic partons, while $\Delta M_{\mathrm{T}}$ and $\Delta P_{\mathrm{T}}$ are the transverse mass and transverse momentum transferred from the jet to the medium.
Here, $m_{\mathrm{T}}$, $p_{\mathrm{T}}$, $y$, and $\phi$ denote the transverse mass, transverse momentum, rapidity, and azimuthal angle of the wake hadrons, respectively.

Besides these final-state effects, jet production is also modified by initial-state cold nuclear matter (CNM) effects, which we incorporate via the EPPS16 nuclear parton distribution functions~\cite{Eskola:2016oht}.
We take the shower partons generated by \textsc{Powheg}+\textsc{Pythia}8 as input to the SHELL transport model.
When the local temperature falls below the critical temperature, these partons fragment into hadrons via Colorless Hadronization.
For $p_{\mathrm{T}} > 5~\mathrm{GeV}/\mathrm{c}$, charm-quark hadronization is dominated by fragmentation, so contributions from coalescence are neglected.
The initial spatial distribution of the partons is determined by sampling with the Monte Carlo Glauber model~\cite{Miller:2007ri}.
The (3+1)D CLVisc hydrodynamic model~\cite{Pang:2018zzo,Pang:2012he} provides the local temperature and fluid velocity of the dynamically evolving bulk medium.
The parameters in CLVisc are tuned to reproduce the corresponding experimental data.


\section{RESULTS}
\label{sec:IV}

\begin{figure*}[!t]
\includegraphics[width=0.90\textwidth]{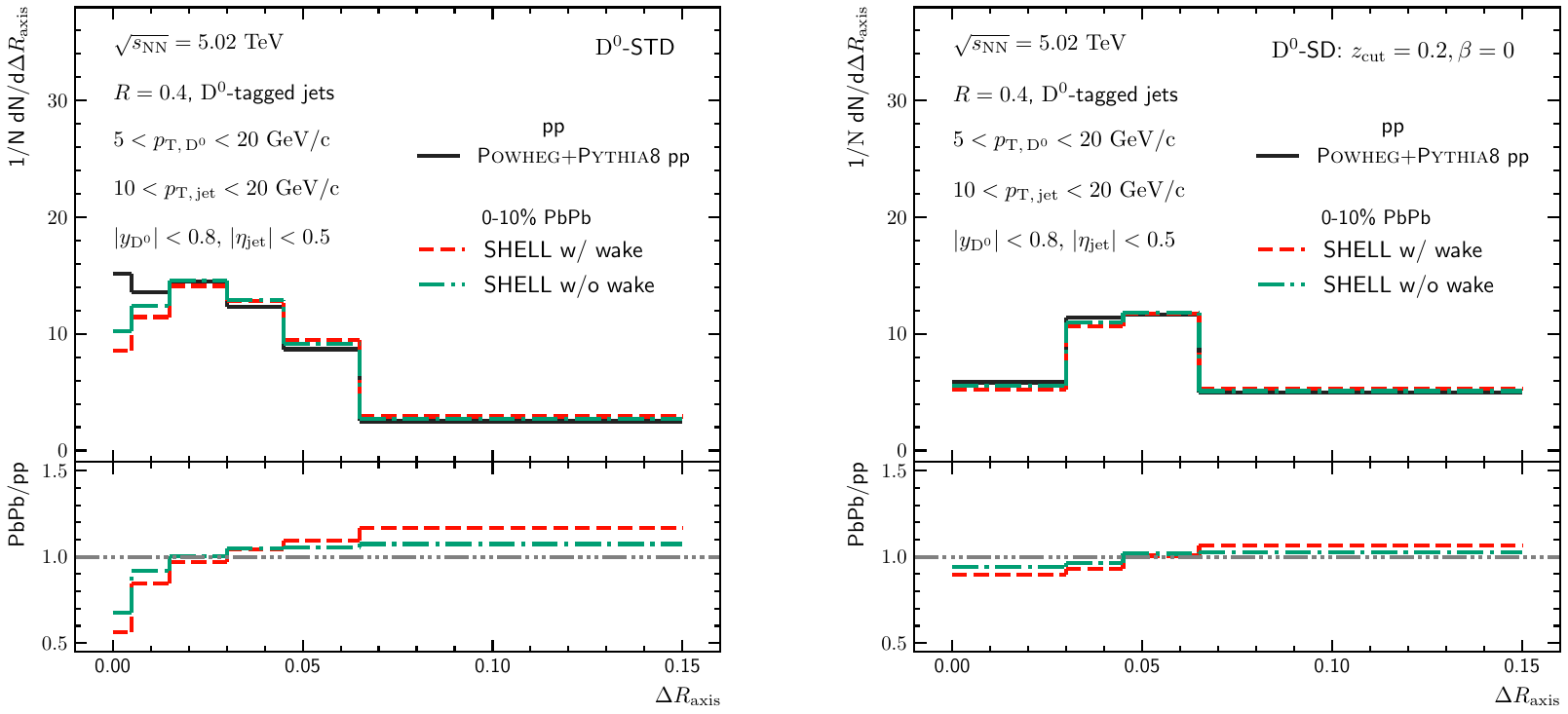}
\caption{Normalized $\Delta R_{\mathrm{D^0\!-\!STD}}$ (left) and $\Delta R_{\mathrm{D^0\!-\!SD}}$ (right) distributions of $\mathrm{D^0}$-tagged jets with $R=0.4$ in pp and 0-10\% PbPb collisions at $\sqrt{s_{\mathrm{NN}}}=5.02$~TeV for $5 < p_{\mathrm{T,\,D^0}} < 20$~GeV/$c$ and $10 < p_{\mathrm{T,\,jet}} < 20$~GeV/$c$. }
\label{medium-jets-01}
\end{figure*}

Using the setup described above, we show the normalized $\Delta R_{\mathrm{WTA\!-\!STD}}$ and $\Delta R_{\mathrm{WTA\!-\!SD}}$ distributions for inclusive jets in pp and 0-10\% PbPb collisions at $\sqrt{s_{\mathrm{NN}}} = 5.02~\mathrm{TeV}$ compared to ALICE data in Fig.~\ref{incl-medium}.
Our calculations provide a reasonable description of both $\Delta R_{\mathrm{axis}}$ distributions, and the PbPb/pp ratios reproduce the narrowing trend
observed in the data.
This narrowing can be attributed to a selection bias, whereas jet-medium interactions themselves broaden the $\Delta R_{\rm axis}$ distribution~\cite{Kang:2023ycg}.

Having benchmarked our framework against the inclusive-jet data, we now turn to heavy-flavor jets.
Investigating how the QGP medium modifies the $\Delta R_{\mathrm{axis}}$ distributions of heavy-flavor jets provides insight into heavy-quark energy-loss mechanisms.
In what follows, we present systematic predictions of these modifications for various $\Delta R_{\rm axis}$ distributions in nucleus--nucleus collisions.
Unless otherwise specified, all distributions shown below are normalized to the number of jets in their respective jet samples in pp and PbPb collisions.

In Fig.~\ref{medium-jets-01}, we show our calculated $\Delta R_{\mathrm{D^0\!-\!STD}}$ and $\Delta R_{\mathrm{D^0\!-\!SD}}$ distributions of $\mathrm{D^0}$-tagged jets in pp and 0-10\% PbPb collisions for $10 < p_{\mathrm{T,\,jet}} < 20$~GeV/$c$ at $\sqrt{s_{\mathrm{NN}}} = 5.02~\mathrm{TeV}$.
The $\Delta R_{\mathrm{D^0\!-\!STD}}$ distributions become markedly broader in PbPb collisions than in pp collisions.
This trend is more clearly observed in the PbPb/pp ratio, with suppression at small $\Delta R_{\mathrm{axis}}$ and enhancement at large $\Delta R_{\mathrm{axis}}$.
In our framework, elastic and inelastic interactions between charm quarks and the QGP medium are described by the Langevin mechanism and medium-induced gluon radiation, respectively.
On the one hand, the stochastic term $\vec{\xi}$ in Eq.~(\ref{eq:3}) induces momentum diffusion, shifting charm quarks toward larger $r$ inside the jet.
On the other hand, the $-\vec{p}_{\mathrm{g}}$ term in Eq.~(\ref{eq:3}) accounts for the momentum recoil associated with medium-induced gluon radiation.
Besides modifying the momentum and propagation direction of charm quarks, the radiated particles further shift the $\mathrm{STD}$ axis away from the $\mathrm{D^0}$ axis.
By comparing the $\Delta R_{\mathrm{D^0\!-\!STD}}$ distributions with and without wake particles, we observe that the medium response leads to a modest but visible shift toward larger $\Delta R_{\mathrm{D^0\!-\!STD}}$.
To clarify how this picture is modified once soft wide-angle radiation is removed, we now turn to the groomed observable $\Delta R_{\mathrm{D^0\!-\!SD}}$, using the Soft Drop grooming parameters $z_{\mathrm{cut}} = 0.2$ and $\beta = 0$.
As discussed in Sec.~\ref{sec:II}, the $\Delta R_{\mathrm{D^0\!-\!SD}}$ distribution in pp collisions is less concentrated at small $\Delta R_{\mathrm{axis}}$ than its ungroomed counterpart.
Relative to the pp baseline, the distribution in PbPb collisions shifts toward larger $\Delta R_{\mathrm{axis}}$, consistent with medium-induced broadening.
However, this modification is weaker than that of $\Delta R_{\mathrm{D^0\!-\!STD}}$, since Soft Drop removes part of the soft constituents associated with medium-induced radiation and medium response.

\begin{figure*}[t]
\includegraphics[width=0.90\textwidth]{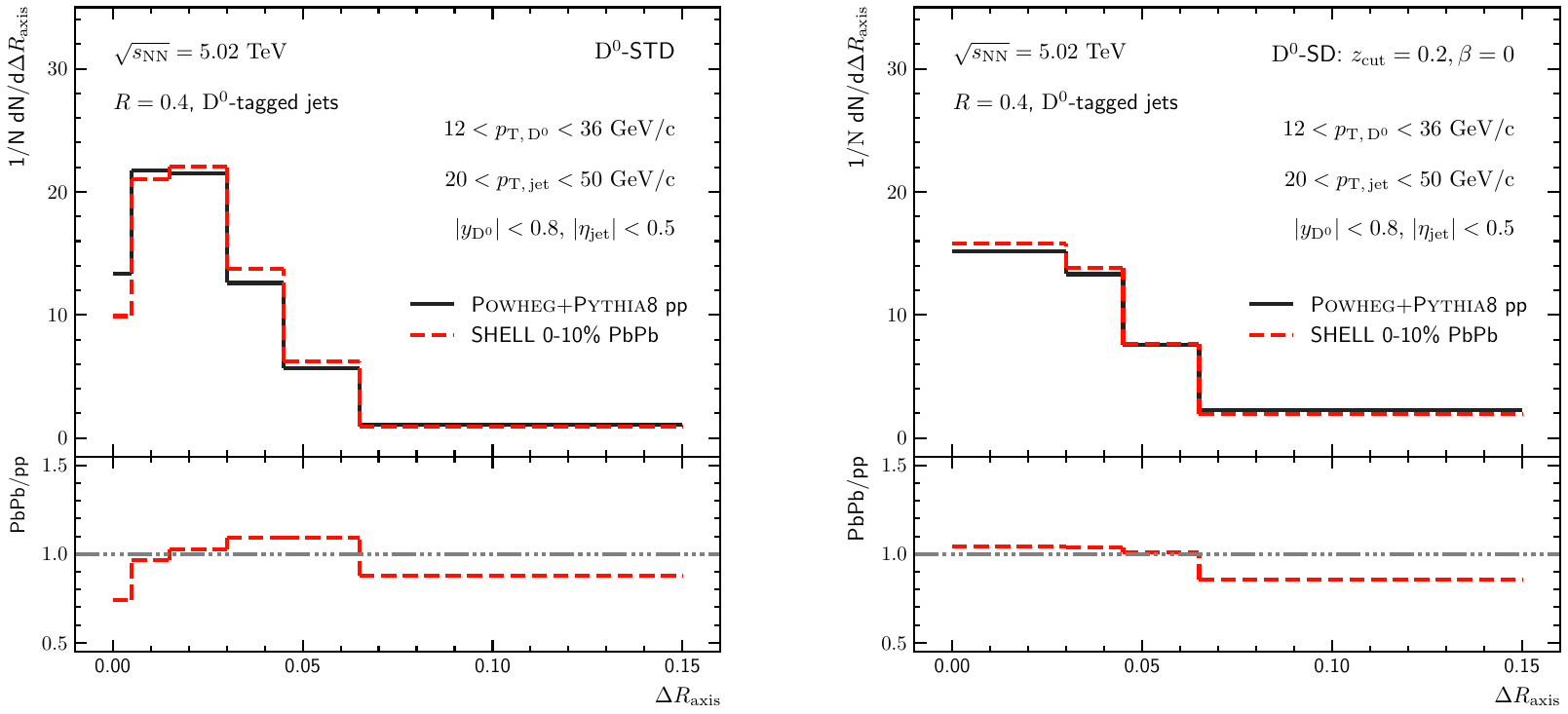}
\caption{Normalized $\Delta R_{\mathrm{D^0\!-\!STD}}$ (left) and $\Delta R_{\mathrm{D^0\!-\!SD}}$ (right) distributions of $\mathrm{D^0}$-tagged jets with $R=0.4$ in pp and  0-10\% PbPb collisions at $\sqrt{s_{\mathrm{NN}}} = 5.02~\mathrm{TeV}$ for $12 < p_{\mathrm{T,\,D^0}} < 36$~GeV/$c$ and $20 < p_{\mathrm{T,\,jet}} < 50$~GeV/$c$. }
\label{medium-jets-02}
\end{figure*}

In Fig.~\ref{medium-jets-02}, we calculate $\Delta R_{\mathrm{D^0\!-\!STD}}$ and $\Delta R_{\mathrm{D^0\!-\!SD}}$ distributions in pp and 0-10\% PbPb collisions for the higher-$p_{\mathrm{T}}$ jet interval, $20 < p_{\mathrm{T,\,jet}} < 50$~GeV/$c$.
Compared with the lower-$p_{\mathrm{T}}$ results in Fig.~\ref{medium-jets-01}, higher-$p_{\mathrm{T}}$ jets are shown to have narrower $\Delta R_{\mathrm{D^0\!-\!STD}}$ and $\Delta R_{\mathrm{D^0\!-\!SD}}$ distributions in both pp and PbPb collisions.
A similar $p_{\mathrm{T}}$-dependent narrowing of these $\Delta R_\mathrm{axis}$ distributions has been observed in inclusive jets~\cite{ALICE:2022rdg,ALICE:2023dwg}.
Notably, the sharp near-zero peak present in the lower-$p_{\mathrm{T}}$ pp distribution is no longer visible in the higher-$p_{\mathrm{T}}$ interval.
This behavior is consistent with the decrease of the dead-cone angle $\theta \sim m_\mathrm{Q}/E_\mathrm{Q}$ as heavy-quark energy increases, allowing more radiation in the previously suppressed small-angle region.
The medium modification in the higher jet-$p_{\mathrm{T}}$ interval exhibits a nontrivial dependence on $\Delta R_{\mathrm{D^0\!-\!STD}}$.
The PbPb/pp ratio is below unity in the small $\Delta R_\mathrm{axis}$ bin, slightly exceeds unity at intermediate $\Delta R_\mathrm{axis}$, and falls below unity again at large $\Delta R_\mathrm{axis}$.
By contrast, for $\Delta R_\mathrm{D^0\!-\!SD}$, the ratio is close to or slightly above unity at small $\Delta R_\mathrm{axis}$ and below unity at large $\Delta R_\mathrm{axis}$, indicating a smoother, more narrowing-like modification.
A sizable fraction of highly asymmetric jets remains concentrated in the near-zero $\Delta R_\mathrm{axis}$ region in pp collisions. 
Medium-induced broadening shifts these jets toward larger $\Delta R_\mathrm{axis}$ values, depleting the near-zero region while contributing to the mild enhancement. 
Wider jets tend to be more strongly quenched by the medium and are therefore more likely to fall below the selection threshold.
Combined with the steeply falling jet $p_{\mathrm{T}}$ spectrum above 20~GeV/$c$, this preferential quenching can lead to a depletion at large $\Delta R_\mathrm{axis}$.
A similar survivor-bias effect has also been discussed by the CMS Collaboration in the measurement of jet-axis decorrelation~\cite{CMS:2026szl}.
Soft Drop grooming preferentially removes these highly asymmetric jets, reducing this broadening effect and resulting in a clearer narrowing-like modification.
This interpretation is consistent with studies of jet angularities, where selection bias was also found to become increasingly important for higher-$p_{\mathrm{T}}$ jets~\cite{Li:2024pfi}.

\begin{figure*}[!t]
\includegraphics[width=0.96\textwidth]{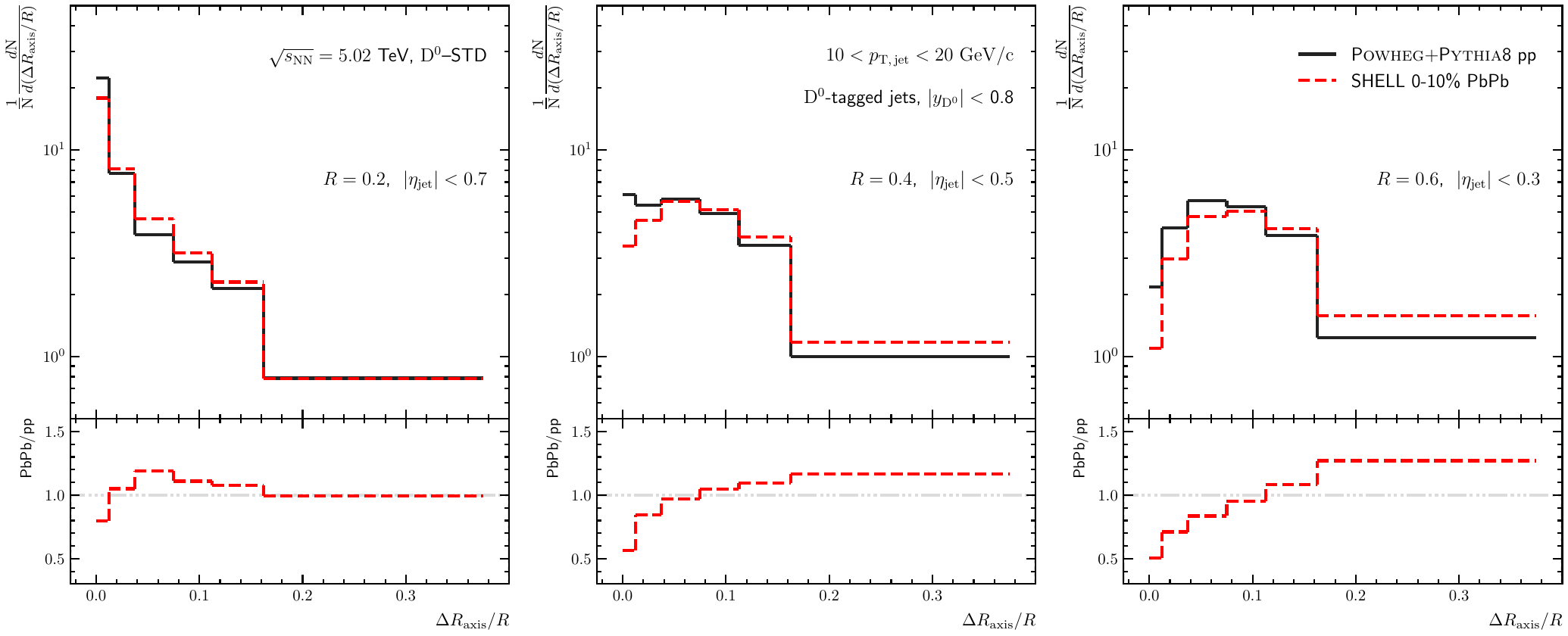}
\caption{Normalized $\Delta R_{\mathrm{D^0\!-\!STD}}/R$ distributions of $\mathrm{D^0}$-tagged jets in pp and 0-10\% PbPb collisions with $R =$ 0.2, 0.4 and 0.6 (from left to right) for $10 < p_{\mathrm{T}, \mathrm{jet}} < 20$~GeV/$c$ at $\sqrt{s_{\mathrm{NN}}} = 5.02~\mathrm{TeV}$. The PbPb/pp ratios are presented in the lower panels.}
\label{medium-radii}
\end{figure*}

The normalized distributions of the scaled variable $\Delta R_{\mathrm{D^0\!-\!STD}}/R$ for $\mathrm{D^0}$-tagged jets with different $R$ values are presented in Fig.~\ref{medium-radii}.
Since the characteristic scale of $\Delta R_{\mathrm{D^0\!-\!STD}}$ is proportional to the jet radius, this rescaling facilitates a direct comparison across different radii.
As $R$ increases, the $\Delta R_{\mathrm{D^0\!-\!STD}}/R$ distributions become broader in pp collisions.
This is because a larger $R$ includes more wide-angle radiation emitted at angles beyond the dead-cone region, and in particular reduces the fraction of jets that contain only a single $\mathrm{D^0}$ meson.
We observe that the nuclear modification is small for jets with $R=0.2$.
With increasing $R$, a clear broadening of the $\Delta R_{\mathrm{D^0\!-\!STD}}/R$ distribution is observed in PbPb collisions.
This observed $R$ dependence arises because the $\mathrm{D^0}$ axis is determined solely by the $\mathrm{D^0}$ meson direction and is thus independent of $R$.
However, a larger jet radius captures more hadrons originating from medium-induced gluon radiation and the medium response, which pull the STD axis further away from the $\mathrm{D^0}$ direction.

\begin{figure*}[!t]
\includegraphics[width=0.96\textwidth]{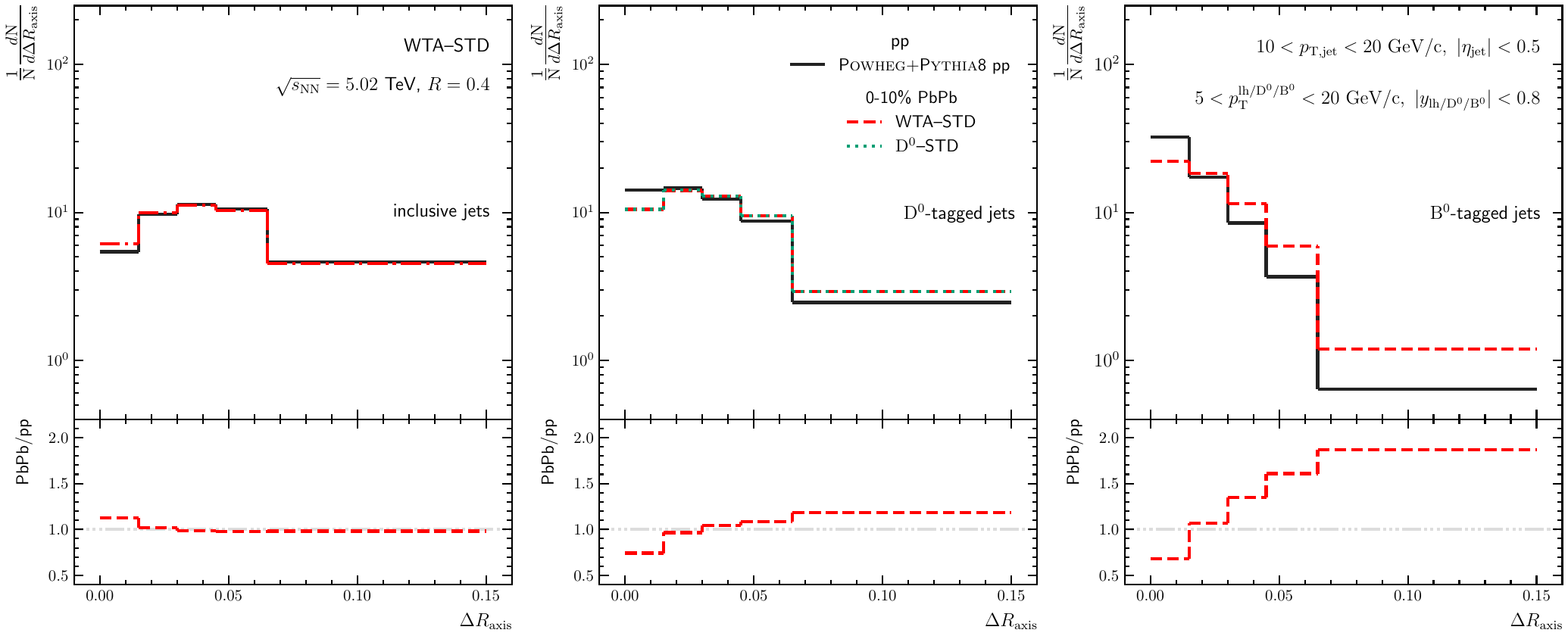}
\caption{Normalized $\Delta R_{\mathrm{WTA\!-\!STD}}$ distributions of inclusive, $\mathrm{D^0}$-tagged and $\mathrm{B^0}$-tagged jets (from left to right) in pp and 0-10\% PbPb collisions for $10 < p_{\mathrm{T}, \mathrm{jet}} < 20$~GeV/$c$ with $R = 0.4$. The middle panel additionally shows the $\Delta R_{\mathrm{D^0\!-\!STD}}$ distribution in PbPb collisions. The PbPb/pp ratios are shown in the lower panels.}
\label{nuclear-type}
\end{figure*}

Moreover, the flavor dependence of nuclear modification is crucial for understanding jet quenching.
We compare the normalized $\Delta R_{\mathrm{WTA\!-\!STD}}$ distributions for inclusive, $\mathrm{D^0}$-tagged, and $\mathrm{B^0}$-tagged jets in Fig.~\ref{nuclear-type}.
We also present the $\Delta R_{\mathrm{D^0\!-\!STD}}$ distribution in PbPb collisions, which is in good agreement with the $\Delta R_{\mathrm{WTA\!-\!STD}}$ distribution.
As shown in Li \textit{et al.}~\cite{Li:2022tcr}, the $\mathrm{B}^0$ meson tends to carry a larger fraction of the jet momentum than the $\mathrm{D}^0$ meson, which is expected to make the $\mathrm{B}^0$ even more closely aligned with the WTA axis. 
Accordingly, the $\Delta R_{\mathrm{B^0\!-\!STD}}$ and $\Delta R_{\mathrm{WTA\!-\!STD}}$ distributions for B$^0$-tagged jets are also consistent with each other in both pp and PbPb collisions.
The cuts $p_{\mathrm{T}} > 5~\mathrm{GeV}/\mathrm{c}$ and $|y|<0.8$ are applied to the leading hadron (lh) in inclusive jets and to the tagged meson in $\mathrm{D^0}$- and $\mathrm{B^0}$-tagged jets.
In pp collisions, the $\Delta R_{\mathrm{WTA\!-\!STD}}$ distributions for inclusive jets are broader, characterized by a shoulder at intermediate $\Delta R_{\mathrm{axis}}$ and a longer tail extending to large $\Delta R_{\mathrm{axis}}$.
The distributions become progressively narrower from inclusive to \(\mathrm{D^0}\)-tagged and then to \(\mathrm{B^0}\)-tagged jets, with the distribution increasingly concentrated near $\Delta R_{\mathrm{axis}} \approx 0$.
This mass ordering arises because vacuum gluon radiation of heavy quarks at small angles is suppressed by the dead-cone effect, so the soft constituents in heavy-flavor jets are much less effective at displacing the STD axis from the WTA axis.
A qualitatively similar mass-ordering behavior is observed in PbPb collisions.
Despite this common mass ordering, the nuclear modifications relative to their respective pp baselines differ among the three jet types.
For inclusive jets, we observe that the $\Delta R_{\mathrm{WTA\!-\!STD}}$ distribution in PbPb collisions is slightly narrower than that in pp collisions.
This result is consistent with the ALICE measurement~\cite{ALICE:2023dwg} and the calculations by Kang \emph{et~al}.~\cite{Kang:2023ycg}, which together support the selection bias interpretation of the observed narrowing.
Energy loss preferentially shifts wider inclusive jets out of the selected $p_{\mathrm{T}}$ interval, biasing the remaining sample toward narrower jets and masking medium-induced broadening.
In contrast, the $\Delta R_{\mathrm{WTA\!-\!STD}}$ distributions of \(\mathrm{D^0}\)- and \(\mathrm{B^0}\)-tagged jets exhibit an overall shift toward larger values of $\Delta R_{\mathrm{axis}}$, further supporting the presence of intra-jet broadening.
The smaller energy loss of heavy-flavor jets, particularly $\mathrm{B^0}$-tagged jets, is expected to weaken this bias and reveal the broadening.
The PbPb/pp ratio indicates stronger nuclear modification for $\mathrm{B^0}$-tagged jets than for $\mathrm{D^0}$-tagged jets, with an enhancement of up to a factor of 1.9 at large $\Delta R_{\mathrm{WTA-STD}}$.
The normalized $\Delta R_{\mathrm{WTA\!-\!STD}}$ distribution of $\mathrm{B^0}$-tagged jets in pp collisions is considerably steeper than that of $
\mathrm{D^0}$-tagged jets, with a substantially smaller fraction of $\mathrm{B^0}$-tagged jets populating the large $\Delta R_{\mathrm{WTA\!-\!STD}}$
region.
Consequently, a given shift in $\Delta R_{\mathrm{WTA\!-\!STD}}$ produces a larger relative change in the PbPb/pp ratio for $\mathrm{B^0}$-tagged jets, leading to a stronger apparent nuclear modification even though the absolute energy loss is smaller.

\section{SUMMARY}
\label{sec:V}

In this work, we present a theoretical study of the medium modification of the angle between heavy-flavor jet axes in PbPb collisions at $\sqrt{s_\text{NN}}=5.02~\text{TeV}$.
The initial production of heavy-flavor jets in pp collisions is simulated using \textsc{Powheg}+\textsc{Pythia}8, while the in-medium jet propagation in nucleus--nucleus collisions is simulated by the SHELL transport model, which considers both elastic and inelastic jet-medium interactions.

We discuss normalized $\Delta R_\mathrm{axis}$ distributions in pp collisions and find good agreement with ALICE measurements. 
Owing to the dominance of the $\mathrm{D^0}$ meson momentum within the jet, we find that the $\Delta R_{\mathrm{D^0\!-\!STD}}$ and $\Delta R_{\mathrm{WTA\!-\!STD}}$ distributions are nearly identical.
With the Soft Drop algorithm applied, jets with large momentum asymmetry or containing only a single $\mathrm{D^0}$ meson are largely removed from the groomed sample, thereby suppressing the near-zero peak in the $\Delta R_{\mathrm{D^0\!-\!SD}}$ distribution.
For lower-$p_{\mathrm{T}}$ jets, $10 < p_{\mathrm{T,\,jet}} < 20~\mathrm{GeV}/c$, both  $\Delta R_{\mathrm{D^0\!-\!STD}}$ and $\Delta R_{\mathrm{D^0\!-\!SD}}$ exhibit suppression at small $\Delta R_{\mathrm{axis}}$ and enhancement at large $\Delta R_{\mathrm{axis}}$, indicating medium-induced intra-jet broadening, although the nuclear modification is weaker for the latter. 
For higher-$p_{\mathrm{T}}$ jets, $20 < p_{\mathrm{T,\,jet}} < 50~\mathrm{GeV}/c$, the medium modification shows a depletion at small and large $\Delta R_{\mathrm{axis}}$ together with a mild enhancement at intermediate $\Delta R_{\mathrm{axis}}$, reflecting a competition between medium-induced broadening and the preferential quenching of wider jets.
Soft Drop grooming reduces the sensitivity to soft wide-angle radiation, leading to a smoother and more pronounced narrowing-like modification for $\Delta R_{\mathrm{D^0\!-\!SD}}$.
The normalized $\Delta R_{\mathrm{D^0\!-\!STD}}/R$ distribution broadens with increasing jet radius in pp collisions.
In PbPb collisions, the larger jet cone captures more radiated gluons and medium response particles, causing the STD axis to misalign with the $\mathrm{D^0}$ direction and leading to stronger medium modification.
The normalized $\Delta R_{\mathrm{WTA\!-\!STD}}$ distributions become progressively narrower from inclusive jets to $\mathrm{D^0}$-tagged jets and then to $\mathrm{B^0}$-tagged jets.
While inclusive jets show slight narrowing in PbPb collisions due to selection bias, the smaller energy loss of heavy-flavor jets weakens this bias, allowing the medium-induced broadening to become more visible.
Owing to the steeper pp baseline, the PbPb/pp ratio for $\mathrm{B^0}$-tagged jets exhibits a stronger medium modification than for $\mathrm{D^0}$-tagged jets.
Future measurements could test these predictions, probe intra-jet broadening, and provide complementary constraints on theoretical energy-loss models.

\begin{acknowledgements}
The work was supported by the National Natural Science Foundation of China with Project No. 12535010 and the China Scholarship Council under Grant No. 202406770090.
\end{acknowledgements}


\begin{thebibliography}{10}


\bibitem{Freedman:1976ub}
B.~A.~Freedman and L.~D.~McLerran,
Phys. Rev. D \textbf{16} (1977), 1169
\bibitem{Shuryak:1977ut}
E.~V.~Shuryak,
Sov. Phys. JETP \textbf{47}, 212-219 (1978)
\bibitem{Busza:2018rrf}
W.~Busza, K.~Rajagopal and W.~van der Schee,
Ann. Rev. Nucl. Part. Sci. \textbf{68}, 339-376 (2018)
[arXiv:1802.04801 [hep-ph]].


\bibitem{Song:2024hvv}
T.~Song, I.~Grishmanovskii, O.~Soloveva and E.~Bratkovskaya,
Phys. Rev. C \textbf{110}, no.3, 034906 (2024)
[arXiv:2404.00425 [nucl-th]].
\bibitem{Zhang:2007yoa}
B.~W.~Zhang, C.~M.~Ko and W.~Liu,
Phys. Rev. C \textbf{77}, 024901 (2008)
[arXiv:0709.1684 [nucl-th]].


\bibitem{STAR:2014wif}
L.~Adamczyk \textit{et al.} [STAR],
Phys. Rev. Lett. \textbf{113}, no.14, 142301 (2014)
[erratum: Phys. Rev. Lett. \textbf{121}, no.22, 229901 (2018)]
[arXiv:1404.6185 [nucl-ex]].
\bibitem{CMS:2017uoy}
A.~M.~Sirunyan \textit{et al.} [CMS],
Phys. Rev. Lett. \textbf{119}, no.15, 152301 (2017)
[arXiv:1705.04727 [hep-ex]].
\bibitem{CMS:2017qjw}
A.~M.~Sirunyan \textit{et al.} [CMS],
Phys. Lett. B \textbf{782}, 474-496 (2018)
[arXiv:1708.04962 [nucl-ex]].
\bibitem{Ke:2018tsh}
W.~Ke, Y.~Xu and S.~A.~Bass,
Phys. Rev. C \textbf{98}, no.6, 064901 (2018)
[arXiv:1806.08848 [nucl-th]].
\bibitem{He:2014cla}
M.~He, R.~J.~Fries and R.~Rapp,
Phys. Lett. B \textbf{735}, 445-450 (2014)
[arXiv:1401.3817 [nucl-th]].
\bibitem{Cao:2015hia}
S.~Cao, G.~Y.~Qin and S.~A.~Bass,
Phys. Rev. C \textbf{92}, no.2, 024907 (2015)
[arXiv:1505.01413 [nucl-th]].

\bibitem{STAR:2017kkh}
L.~Adamczyk \textit{et al.} [STAR],
Phys. Rev. Lett. \textbf{118}, no.21, 212301 (2017)
[arXiv:1701.06060 [nucl-ex]].
\bibitem{ALICE:2017pbx}
S.~Acharya \textit{et al.} [ALICE],
Phys. Rev. Lett. \textbf{120}, no.10, 102301 (2018)
[arXiv:1707.01005 [nucl-ex]].
\bibitem{CMS:2017vhp}
A.~M.~Sirunyan \textit{et al.} [CMS],
Phys. Rev. Lett. \textbf{120}, no.20, 202301 (2018)
[arXiv:1708.03497 [nucl-ex]].
\bibitem{STAR:2019clv}
J.~Adam \textit{et al.} [STAR],
Phys. Rev. Lett. \textbf{123}, no.16, 162301 (2019)
[arXiv:1905.02052 [nucl-ex]].
\bibitem{CMS:2021qqk}
A.~Tumasyan \textit{et al.} [CMS],
Phys. Rev. Lett. \textbf{129}, no.2, 022001 (2022)
[arXiv:2112.12236 [hep-ex]].
\bibitem{Xu:2025ivv}
Z.~X.~Xu, W.~Dai, B.~W.~Zhang, J.~Zhao and P.~Zhuang,
Phys. Rev. Lett. \textbf{136}, no.23, 232301 (2026)
[arXiv:2510.16299 [nucl-th]].
\bibitem{vanHees:2007me}
H.~van Hees, M.~Mannarelli, V.~Greco and R.~Rapp,
Phys. Rev. Lett. \textbf{100}, 192301 (2008)
[arXiv:0709.2884 [hep-ph]].
\bibitem{vanHees:2005wb}
H.~van Hees, V.~Greco and R.~Rapp,
Phys. Rev. C \textbf{73}, 034913 (2006)
[arXiv:nucl-th/0508055 [nucl-th]].
\bibitem{Alberico:2013bza}
W.~M.~Alberico, A.~Beraudo, A.~De Pace, A.~Molinari, M.~Monteno, M.~Nardi, F.~Prino and M.~Sitta,
Eur. Phys. J. C \textbf{73}, 2481 (2013)
[arXiv:1305.7421 [hep-ph]].
\bibitem{Cao:2016gvr}
S.~Cao, T.~Luo, G.~Y.~Qin and X.~N.~Wang,
Phys. Rev. C \textbf{94}, no.1, 014909 (2016)
[arXiv:1605.06447 [nucl-th]].
\bibitem{Das:2016cwd}
S.~K.~Das, S.~Plumari, S.~Chatterjee, J.~Alam, F.~Scardina and V.~Greco,
Phys. Lett. B \textbf{768}, 260-264 (2017)
[arXiv:1608.02231 [nucl-th]].
\bibitem{Xu:2015bbz}
J.~Xu, J.~Liao and M.~Gyulassy,
JHEP \textbf{02}, 169 (2016)
[arXiv:1508.00552 [hep-ph]].
\bibitem{Cao:2011et}
S.~Cao and S.~A.~Bass,
Phys. Rev. C \textbf{84}, 064902 (2011)
[arXiv:1108.5101 [nucl-th]].
\bibitem{Moore:2004tg}
G.~D.~Moore and D.~Teaney,
Phys. Rev. C \textbf{71}, 064904 (2005)
[arXiv:hep-ph/0412346 [hep-ph]].
\bibitem{Cao:2013ita}
S.~Cao, G.~Y.~Qin and S.~A.~Bass,
Phys. Rev. C \textbf{88}, 044907 (2013)
[arXiv:1308.0617 [nucl-th]].

\bibitem{STAR:2019ank}
J.~Adam \textit{et al.} [STAR],
Phys. Rev. Lett. \textbf{124}, no.17, 172301 (2020)
[arXiv:1910.14628 [nucl-ex]].
\bibitem{ALICE:2021bib}
S.~Acharya \textit{et al.} [ALICE],
Phys. Lett. B \textbf{839}, 137796 (2023)
[arXiv:2112.08156 [nucl-ex]].
\bibitem{Cao:2019iqs}
S.~Cao, K.~J.~Sun, S.~Q.~Li, S.~Y.~F.~Liu, W.~J.~Xing, G.~Y.~Qin and C.~M.~Ko,
Phys. Lett. B \textbf{807}, 135561 (2020)
[arXiv:1911.00456 [nucl-th]].
\bibitem{He:2019vgs}
M.~He and R.~Rapp,
Phys. Rev. Lett. \textbf{124}, no.4, 042301 (2020)
[arXiv:1905.09216 [nucl-th]].


\bibitem{Dong:2019byy}
X.~Dong, Y.~J.~Lee and R.~Rapp,
Ann. Rev. Nucl. Part. Sci. \textbf{69}, 417-445 (2019)
[arXiv:1903.07709 [nucl-ex]].
\bibitem{Cao:2018ews}
S.~Cao, G.~Coci, S.~K.~Das, W.~Ke, S.~Y.~F.~Liu, S.~Plumari, T.~Song, Y.~Xu, J.~Aichelin and S.~Bass, \textit{et al.}
Phys. Rev. C \textbf{99}, no.5, 054907 (2019)
[arXiv:1809.07894 [nucl-th]].




\bibitem{ALICE:2022phr}
S.~Acharya \textit{et al.} [ALICE],
Phys. Rev. Lett. \textbf{131}, no.19, 192301 (2023)
[arXiv:2208.04857 [nucl-ex]].
\bibitem{Wang:2022yrp}
L.~Wang, J.~W.~Kang, Q.~Zhang, S.~Shen, W.~Dai, B.~W.~Zhang and E.~Wang,
Chin. Phys. Lett. \textbf{40}, no.3, 032101 (2023)
[arXiv:2211.13674 [nucl-th]].
\bibitem{ALICE:2022mur}
S.~Acharya \textit{et al.} [ALICE],
JHEP \textbf{06}, 133 (2023)
[arXiv:2204.10167 [nucl-ex]].
\bibitem{Li:2022tcr}
Y.~Li, S.~Wang and B.~W.~Zhang,
Phys. Rev. C \textbf{108}, no.2, 024905 (2023)
[arXiv:2209.00548 [hep-ph]].
\bibitem{ALargeIonColliderExperiment:2026ddj}
D.~Ali Hassan Abdallah \textit{et al.} [A Large Ion Collider Experiment and ALICE],
Phys. Rev. D \textbf{114}, no.11, 112005 (2026)
[arXiv:2606.20028 [nucl-ex]].
\bibitem{Li:2024pfi}
Y.~Li, S.~Y.~Chen, W.~X.~Kong, S.~Wang and B.~W.~Zhang,
Chin. Phys. Lett. \textbf{42}, no.1, 011201 (2025)
[arXiv:2409.12742 [hep-ph]].

\bibitem{ALICE:2025igw}
S.~Acharya \textit{et al.} [ALICE],
Phys. Rev. Lett. \textbf{137}, no.24, 241902 (2026)
[arXiv:2504.03431 [hep-ex]].
\bibitem{Xing:2024yrb}
W.~J.~Xing, S.~Cao, G.~Y.~Qin and X.~N.~Wang,
Phys. Rev. Lett. \textbf{134}, no.5, 052301 (2025)
[arXiv:2409.12843 [hep-ph]].

\bibitem{ALICE:2025ygv}
S.~Acharya \textit{et al.} [ALICE],
Phys. Rev. D \textbf{112}, no.9, 092012 (2025)
[arXiv:2504.02571 [hep-ex]].

\bibitem{Cacciari:2008gp}
M.~Cacciari, G.~P.~Salam and G.~Soyez,
JHEP \textbf{04}, 063 (2008)
[arXiv:0802.1189 [hep-ph]].
\bibitem{Dokshitzer:1997in}
Y.~L.~Dokshitzer, G.~D.~Leder, S.~Moretti and B.~R.~Webber,
JHEP \textbf{08}, 001 (1997)
[arXiv:hep-ph/9707323 [hep-ph]].
\bibitem{Larkoski:2014wba}
A.~J.~Larkoski, S.~Marzani, G.~Soyez and J.~Thaler,
JHEP \textbf{05}, 146 (2014)
[arXiv:1402.2657 [hep-ph]].
\bibitem{Bertolini:2013iqa}
D.~Bertolini, T.~Chan and J.~Thaler,
JHEP \textbf{04}, 013 (2014)
[arXiv:1310.7584 [hep-ph]].


\bibitem{Cal:2019gxa}
P.~Cal, D.~Neill, F.~Ringer and W.~J.~Waalewijn,
JHEP \textbf{04}, 211 (2020)
[arXiv:1911.06840 [hep-ph]].

\bibitem{ALICE:2022rdg}
S.~Acharya \textit{et al.} [ALICE],
JHEP \textbf{07}, 201 (2023)
[arXiv:2211.08928 [nucl-ex]].
\bibitem{ALICE:2023dwg}
S.~Acharya \textit{et al.} [ALICE],
Phys. Rev. C \textbf{113}, no.4, 044905 (2026)
[arXiv:2303.13347 [nucl-ex]].


\bibitem{Kang:2023ycg}
J.~W.~Kang, S.~Wang, L.~Wang and B.~W.~Zhang,
Phys. Rev. C \textbf{111}, no.5, 054905 (2025)
[arXiv:2312.15518 [hep-ph]].

\bibitem{CMS:2026szl}
A.~Hayrapetyan \textit{et al.} [CMS],
[arXiv:2602.18279 [nucl-ex]].

\bibitem{Dokshitzer:1991fd}
Y.~L.~Dokshitzer, V.~A.~Khoze and S.~I.~Troian,
J. Phys. G \textbf{17}, 1602-1604 (1991)
\bibitem{ALICE:2021aqk}
S.~Acharya \textit{et al.} [ALICE],
Nature \textbf{605}, no.7910, 440-446 (2022)
[erratum: Nature \textbf{607}, no.7920, E22 (2022)]
[arXiv:2106.05713 [nucl-ex]].

\bibitem{Zhang:2003wk}
B.~W.~Zhang, E.~Wang and X.~N.~Wang,
Phys. Rev. Lett. \textbf{93}, 072301 (2004)
[arXiv:nucl-th/0309040 [nucl-th]].
\bibitem{Armesto:2003jh}
N.~Armesto, C.~A.~Salgado and U.~A.~Wiedemann,
Phys. Rev. D \textbf{69}, 114003 (2004)
[arXiv:hep-ph/0312106 [hep-ph]].
\bibitem{Cunqueiro:2022svx}
L.~Cunqueiro, D.~Napoletano and A.~Soto-Ontoso,
Phys. Rev. D \textbf{107}, no.9, 094008 (2023)
[arXiv:2211.11789 [hep-ph]].
\bibitem{Liu:2022kzv}
Y.~F.~Liu, W.~Dai, B.~W.~Zhang and E.~Wang,
Chin. Phys. C \textbf{49}, no.4, 044108 (2025)
[arXiv:2205.14668 [hep-ph]].
\bibitem{Dokshitzer:2001zm}
Y.~L.~Dokshitzer and D.~E.~Kharzeev,
Phys. Lett. B \textbf{519}, 199-206 (2001)
[arXiv:hep-ph/0106202 [hep-ph]].

\bibitem{CMS:2019jis}
A.~M.~Sirunyan \textit{et al.} [CMS],
Phys. Rev. Lett. \textbf{125}, no.10, 102001 (2020)
[arXiv:1911.01461 [hep-ex]].
\bibitem{Wang:2019xey}
S.~Wang, W.~Dai, B.~W.~Zhang and E.~Wang,
Eur. Phys. J. C \textbf{79}, no.9, 789 (2019)
[arXiv:1906.01499 [nucl-th]].
\bibitem{Wang:2020ukj}
S.~Wang, W.~Dai, B.~W.~Zhang and E.~Wang,
Chin. Phys. C \textbf{45}, no.6, 064105 (2021)
[arXiv:2012.13935 [nucl-th]].

\bibitem{Nason:2004rx}
P.~Nason,
JHEP \textbf{11} (2004), 040
[arXiv:hep-ph/0409146 [hep-ph]].
\bibitem{Frixione:2007vw}
S.~Frixione, P.~Nason and C.~Oleari,
JHEP \textbf{11}, 070 (2007)
[arXiv:0709.2092 [hep-ph]].
\bibitem{Alioli:2010xd}
S.~Alioli, P.~Nason, C.~Oleari and E.~Re,
JHEP \textbf{06}, 043 (2010)
[arXiv:1002.2581 [hep-ph]].
\bibitem{Bierlich:2022pfr}
C.~Bierlich, S.~Chakraborty, N.~Desai, L.~Gellersen, I.~Helenius, P.~Ilten, L.~L{\"o}nnblad, S.~Mrenna, S.~Prestel and C.~T.~Preuss, \textit{et al.}
SciPost Phys. Codeb. \textbf{2022}, 8 (2022)
[arXiv:2203.11601 [hep-ph]].
\bibitem{Dulat:2015mca}
S.~Dulat, T.~J.~Hou, J.~Gao, M.~Guzzi, J.~Huston, P.~Nadolsky, J.~Pumplin, C.~Schmidt, D.~Stump and C.~P.~Yuan,
Phys. Rev. D \textbf{93}, no.3, 033006 (2016)
[arXiv:1506.07443 [hep-ph]].
\bibitem{Alioli:2010xa}
S.~Alioli, K.~Hamilton, P.~Nason, C.~Oleari and E.~Re,
JHEP \textbf{04}, 081 (2011)
[arXiv:1012.3380 [hep-ph]].

\bibitem{Putschke:2019yrg}
J.~H.~Putschke, K.~Kauder, E.~Khalaj, A.~Angerami, S.~A.~Bass, S.~Cao, J.~Coleman, L.~Cunqueiro, T.~Dai and L.~Du, \textit{et al.}
[arXiv:1903.07706 [nucl-th]].

\bibitem{Cacciari:2011ma}
M.~Cacciari, G.~P.~Salam and G.~Soyez,
Eur. Phys. J. C \textbf{72}, 1896 (2012)
[arXiv:1111.6097 [hep-ph]].

\bibitem{Dai:2018mhw}
W.~Dai, S.~Wang, S.~L.~Zhang, B.~W.~Zhang and E.~Wang,
Chin. Phys. C \textbf{44}, 104105 (2020)
[arXiv:1806.06332 [nucl-th]].

\bibitem{Wang:2020qwe}
S.~Wang, W.~Dai, B.~W.~Zhang and E.~Wang,
Chin. Phys. C \textbf{47}, no.5, 054102 (2023)
[arXiv:2005.07018 [hep-ph]].

\bibitem{Li:2024uzk}
Y.~Li, S.~Shen, S.~Wang and B.~W.~Zhang,
Nucl. Sci. Tech. \textbf{35}, no.7, 113 (2024)
[arXiv:2401.01706 [hep-ph]].
\bibitem{Wang:2024plm}
S.~Wang, Y.~Li, J.~W.~Kang and B.~W.~Zhang,
Nucl. Sci. Tech. \textbf{37}, no.9, 168 (2026)
[arXiv:2408.10924 [hep-ph]].
\bibitem{Wang:2025mkw}
S.~Wang, S.~Li, J.~W.~Kang, B.~W.~Zhang and E.~Wang,
Sci. China Phys. Mech. Astron. \textbf{69}, no.11, 111011 (2026)
[arXiv:2512.14053 [hep-ph]].
\bibitem{ALICE:2018lyv}
S.~Acharya \textit{et al.} [ALICE],
JHEP \textbf{10}, 174 (2018)
[arXiv:1804.09083 [nucl-ex]].

\bibitem{Guo:2000nz}
X.~F.~Guo and X.~N.~Wang,
Phys. Rev. Lett. \textbf{85}, 3591-3594 (2000)
[arXiv:hep-ph/0005044 [hep-ph]].
\bibitem{Zhang:2004qm}
B.~W.~Zhang, E.~K.~Wang and X.~N.~Wang,
Nucl. Phys. A \textbf{757}, 493-524 (2005)
[arXiv:hep-ph/0412060 [hep-ph]].
\bibitem{Zhang:2003yn}
B.~W.~Zhang and X.~N.~Wang,
Nucl. Phys. A \textbf{720}, 429-451 (2003)
[arXiv:hep-ph/0301195 [hep-ph]].
\bibitem{Majumder:2009ge}
A.~Majumder,
Phys. Rev. D \textbf{85}, 014023 (2012)
[arXiv:0912.2987 [nucl-th]].

\bibitem{Deng:2009ncl}
W.~T.~Deng and X.~N.~Wang,
Phys. Rev. C \textbf{81}, 024902 (2010)
[arXiv:0910.3403 [hep-ph]].

\bibitem{Ma:2018swx}
G.~Y.~Ma, W.~Dai, B.~W.~Zhang and E.~K.~Wang,
Eur. Phys. J. C \textbf{79}, no.6, 518 (2019)
[arXiv:1812.02033 [nucl-th]].

\bibitem{Neufeld:2010xi}
R.~B.~Neufeld,
Phys. Rev. D \textbf{83}, 065012 (2011)
[arXiv:1011.4979 [hep-ph]].

\bibitem{Cooper:1974mv}
F.~Cooper and G.~Frye,
Phys. Rev. D \textbf{10}, 186 (1974)
\bibitem{Casalderrey-Solana:2014bpa}
J.~Casalderrey-Solana, D.~C.~Gulhan, J.~G.~Milhano, D.~Pablos and K.~Rajagopal,
JHEP \textbf{10}, 019 (2014)
[erratum: JHEP \textbf{09}, 175 (2015)]
[arXiv:1405.3864 [hep-ph]].
\bibitem{Casalderrey-Solana:2016jvj}
J.~Casalderrey-Solana, D.~Gulhan, G.~Milhano, D.~Pablos and K.~Rajagopal,
JHEP \textbf{03}, 135 (2017)
[arXiv:1609.05842 [hep-ph]].


\bibitem{Eskola:2016oht}
K.~J.~Eskola, P.~Paakkinen, H.~Paukkunen and C.~A.~Salgado,
Eur. Phys. J. C \textbf{77}, no.3, 163 (2017)
[arXiv:1612.05741 [hep-ph]].

\bibitem{Miller:2007ri}
M.~L.~Miller, K.~Reygers, S.~J.~Sanders and P.~Steinberg,
Ann. Rev. Nucl. Part. Sci. \textbf{57}, 205-243 (2007)
[arXiv:nucl-ex/0701025 [nucl-ex]].


\bibitem{Pang:2018zzo}
L.~G.~Pang, H.~Petersen and X.~N.~Wang,
Phys. Rev. C \textbf{97}, no.6, 064918 (2018)
[arXiv:1802.04449 [nucl-th]].
\bibitem{Pang:2012he}
L.~Pang, Q.~Wang and X.~N.~Wang,
Phys. Rev. C \textbf{86}, 024911 (2012)
[arXiv:1205.5019 [nucl-th]].

\end{thebibliography}

\end{document}